# Reconfigurability in Electromagnetic Metasurfaces and Metamaterials for Antennas systems

**State-of-the-art, Technical approaches, Limitations, and Applications**

**D. Ramaccia[1], *Senior Member, IEEE*, A. Monti[1(*)], *Senior Member, IEEE*,**
**M. Barbuto[2,3], *Senior Member, IEEE,* S. Vellucci[2,3], *Member, IEEE,***
**L. Stefanini[1], *Student Member, IEEE,* A. Toscano[1], *Senior Member, IEEE*,**
**F. Bilotti[1,3], *Fellow, IEEE.***

[1] *ROMA TRE University, Depart. of Industrial, Electronic and Mechanical Engineering, 00146, Rome, Italy.*
[2] *Niccolò Cusano University, Department of Engineering, Via don Carlo Gnocchi 3, 00166, Rome, Italy*
[3] *Virtual Institute for Artificial Electromagnetic Materials and Metamaterials, 1348 Louvain-la-Neuve, Belgium*
*(*) corresponding author: alessio.monti@uniroma3.it*

Manuscript received April 22, 2024; revised December 05, 2024. First published Month XX, 2025. Current version published Month XX, 2025. This work has been developed in the frame of the activities of the Project PULSE, funded by the European Innovation Council under the EIC Pathfinder Open 2022 program (protocol number 10109931). Project website is: https://www.pulse-pathfinder.eu/.

**Abstract:** In this article, we review some of the recent efforts and advancements in the implementation of reconfigurable metasurfaces and metamaterials tailored for antenna applications. Originally limited by fixed properties, these structures are increasingly integrated with different technologies to achieve real-time reconfigurability and versatility in response to evolving operational conditions and constraints. This work investigates the motivations and technical approaches driving this development, with a specific focus on reconfigurable metasurfaces designed for antenna systems operating within a wide portion of the microwave range from L-band (1-2GHz) to K-band (18-27GHz). By analyzing limitations and experimentally validated approaches, the article offers a comprehensive exploration of the performance and limitations of common reconfigurability schemes in microwave metadevices.

## 1. Introduction

Metamaterials, artificial materials composed of sub-wavelength meta-atoms arranged in a periodic or quasi-periodic lattice, have paved the way for groundbreaking electromagnetic (EM) phenomena previously unattainable with natural materials. By designing specific structured unit cells and arranging them in a periodic manner, metamaterials can exhibit exotic EM properties such as negative permittivity and permeability in ranges of frequencies not achievable by using natural materials. However, the bulky volume and fabrication challenges of metamaterials led to the emergence of two-dimensional counterparts known as *metasurfaces*, characterized by thickness much less than the interacting wavelength. From the outset, these structures have shown the capability to manipulate EM wavefronts by tailoring the amplitude, polarization, and phase profile of the electromagnetic wave interacting with it. Therefore, an initial categorization of metasurfaces comes in three primary types: *i)* amplitude modulation, *ii)* polarization conversion, and *iii)* phase tailoring metasurfaces. The first category includes the metasurfaces that modulate the amplitude of EM waves within specific frequency bands, leading to features mimicking those of frequency selective sheets with pass- or stop-band capabilities, aperture shaping sheets, and perfect absorbers. The second category includes the metasurfaces capable of changing the polarization state of the EM wave, allowing to synthetize dual-polarization or circular polarization from a linearly polarized source and vice versa. The last category includes the phase modulation metasurfaces that can manipulate the phase fronts of electromagnetic waves while maintaining a constant amplitude response, enabling functionalities such as beam focusing and shaping.

Thanks to their capabilities, there has been an extraordinary surge in the development of metamaterials and metasurfaces, engineered structures that manipulate electromagnetic waves in novel ways. These advancements hold immense promise to revolutionize numerous technologies, especially antenna technology where the demand for novel functionalities and enhanced performances is continuously growing. While traditional metasurfaces possess fixed functionalities once fabricated, in the open technical literature, a large number of works can be found that present *metastructures with reconfigurable/tunable capabilities*. In this framework, in the last two decades, metamaterials and metasurfaces have undergone a transformation process that implies the integration of other technologies enabling real-time adaptivity according to the specific functionality, operative bandwidth, and required performance level.

In this article, we present and discuss the state-of-the-art, technical approaches, limitations, and applications of reconfigurable electromagnetic metasurfaces and metamaterials for antennas systems. We first present an analysis of the last-20-years open technical literature related to reconfigurable and tunable metastructures, focusing our attention on the motivations behind the continuous growth of published works on the topic. Then, we present and discuss the technical approaches and corresponding limitations for achieving reconfigurability, considering the relevant works in the state-of-the-art that propose reconfigurable metastructures operating within the microwave frequency range, from L-band to K-band, and reporting the experimental validation. Finally, we dedicate a section to static and dynamic reconfigurability, showing the current achievable performances and potential applications in antennas and non-reciprocal systems.

## 2. Twenty years of innovation

The fields of metamaterials and metasurfaces have experienced a remarkable growth in recent years, capturing the imagination of scientists and engineers with their ability to manipulate electromagnetic waves in unconventional ways. Among these advancements, reconfigurable/tunable metamaterials and metasurfaces stand out for their dynamic nature, offering the potential to revolutionize various applications in many fields. But how has this area of research evolved over time? To gain insights, we analyzed publication trends using data extracted from the *Dimensions.ai* platform [1], focusing on articles that mention "Reconfigurable/Tunable Metamaterials" or "Reconfigurable/Tunable Metasurfaces" in their titles, abstracts and/or full text and published between 2004 and 2023.

In Fig. 1, we report a bar chart of the number of publications per year in the two aforementioned categories. We observe a steady and significant increase in the number of publications for both reconfigurable/tunable metamaterials (blue bars) and reconfigurable/tunable metasurfaces (green bars). From 2004 to 2023, publications on reconfigurable/tunable metamaterials saw a remarkable 100-fold growth, rising from less than ten in 2004 to more than 800 in 2022. The growth for reconfigurable/tunable metasurfaces is even more dramatic, surging by over 1000-times, from around one work in 2006 to an astounding 1002 works published in 2023. This exponential growth signifies the growing interest in this field, driven by several key factors. The development of novel materials with tunable properties, advancements in fabrication techniques, and the increasing demand for real-time control of electromagnetic waves have all driven the research on the topic. Interestingly, while both categories exhibit an upward trend, reconfigurable/tunable metasurfaces seem to be outpacing their metamaterial counterparts in terms of publication volume. This might be attributed to their inherent advantages, such as their thinner profile and potentially simpler fabrication, making them more attractive for practical applications. Additionally, the field of metasurfaces, in general, has gained significant traction in recent years, further contributing to this rise in publications.

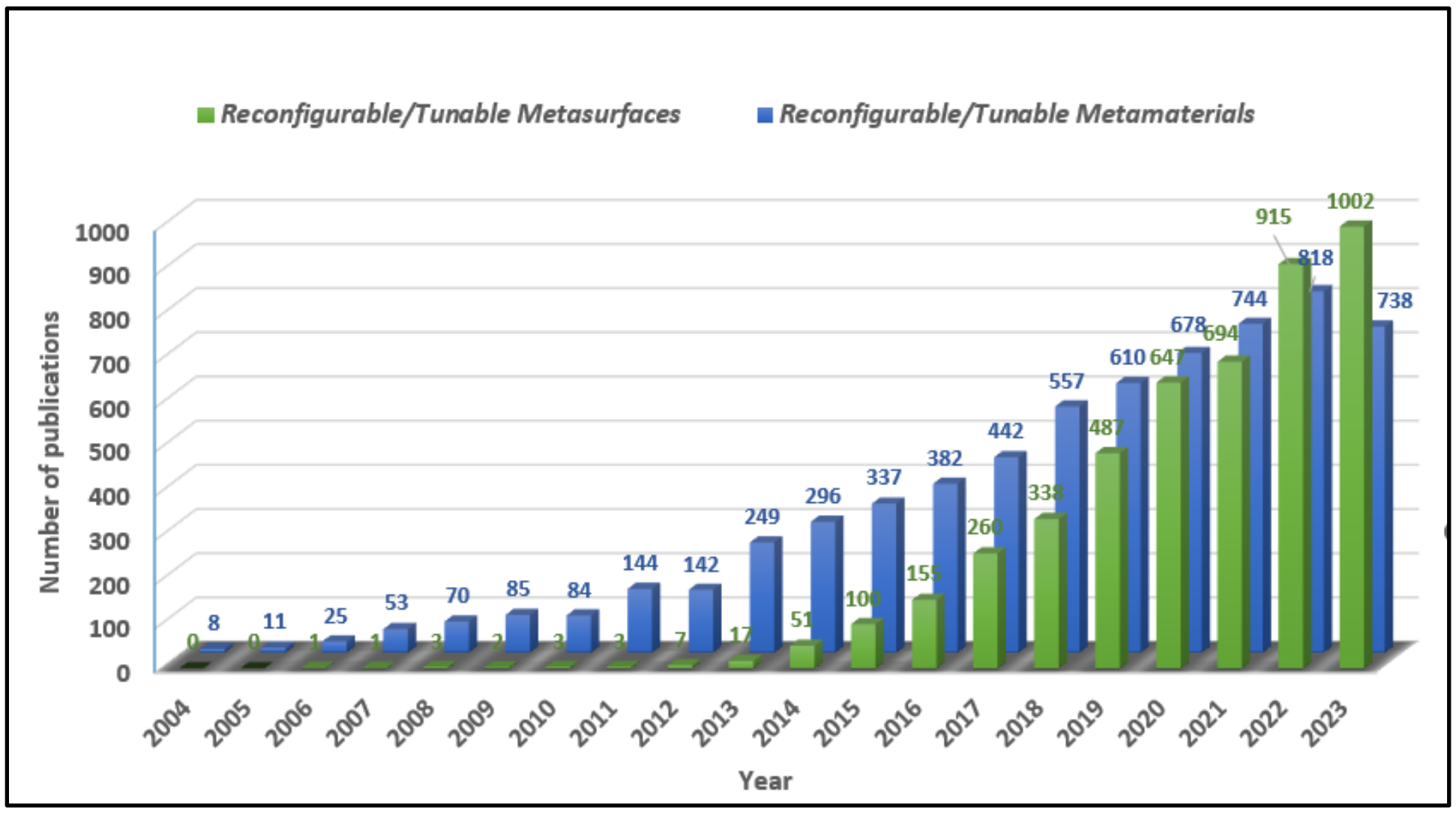

Fig. 1: Number of publications per year.

Beyond the sheer number of publications, it's crucial to investigate deeper into the specific areas of research garnering the most attention. Analyzing the content of these publications would reveal trends in the types of reconfigurable/tunable metamaterials and metasurfaces being explored, their target applications, and the employed actuation mechanisms. Such insights would provide a more nuanced understanding of the field's current landscape and future directions.

## 3. EM Reconfigurability: techniques and fundamental limitations

Electromagnetic reconfigurability is a transformative technology that empowers electromagnetic metastructure to dynamically alter their properties in response to external stimuli [2], [3]. This capability opens a plethora of possibilities for manipulating electromagnetic waves in different operative scenarios and conditions.

Analyzing the content of the works in the state-of-the-art presented in the previous Section, three primary approaches to achieve electromagnetic reconfigurability have emerged: geometrical, material, and electronic reconfigurability. These three approaches, together with their primary implementation methods, are illustrated in Fig. 2. It is clear that all these approaches provide a versatile toolkit for achieving electromagnetic reconfigurability. The choice of approach depends on the specific application requirements, including the desired tuning range, frequency band, and power consumption. In the next sections, we describe the primary methods for achieving such kinds of reconfigurability, as well as their characteristics and limitations.

### *3.1. Geometrical approach: relevant examples and fundamental limitations*

Geometrical tuning is based on a mechanical deformation of the physical structure of the metamaterial and metasurface. It involves manipulating the physical structure of metastructure by dynamically altering the shape, size, orientation of the unit cells, or by changing the distance between the conducting elements of the overall alignment. Since the electromagnetic response of the metamaterial and metasurface is defined by the geometrical properties (recent relevant examples are available in [4]-[5]), the manipulation of the physical structure enables the dynamic tunability, and real-time control of electromagnetic waves interacting with it.

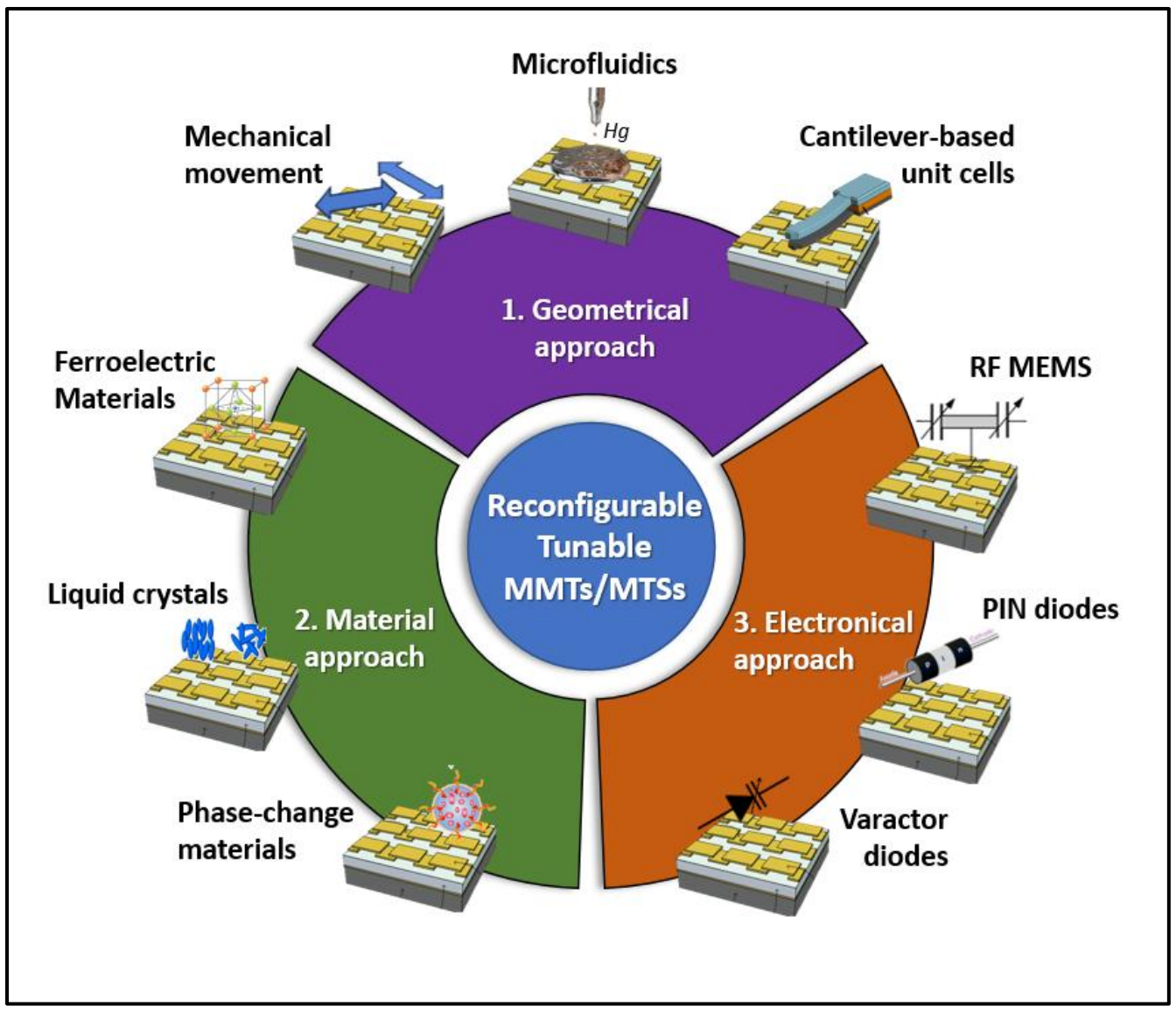

Fig. 2. Representation of the three primary approaches employed for achieving reconfigurability in metamaterials and metasurfaces.

As reported in Fig. 3, the three primary methods are typically employed for achieving geometrical tuning:

- <u>Mechanical Movement</u>: This method is based on the physical movement of the unit cells to modify the interaction level among them. By changing their relative positions or orientations of the elements, the electromagnetic properties of the metamaterial or metasurface can be dynamically tuned. Relevant examples falling in this category are reported in [6]-[7].
- <u>Microfluidics</u>: This approach utilizes microfluidic channels to control the movement of fluids within the metamaterial or metasurface structure. By altering the fluid distribution, the effective electromagnetic parameters of the metamaterial or metasurface can be modified, leading to a change in its electromagnetic response. In this case, a relevant example falling in this category is reported in [8].

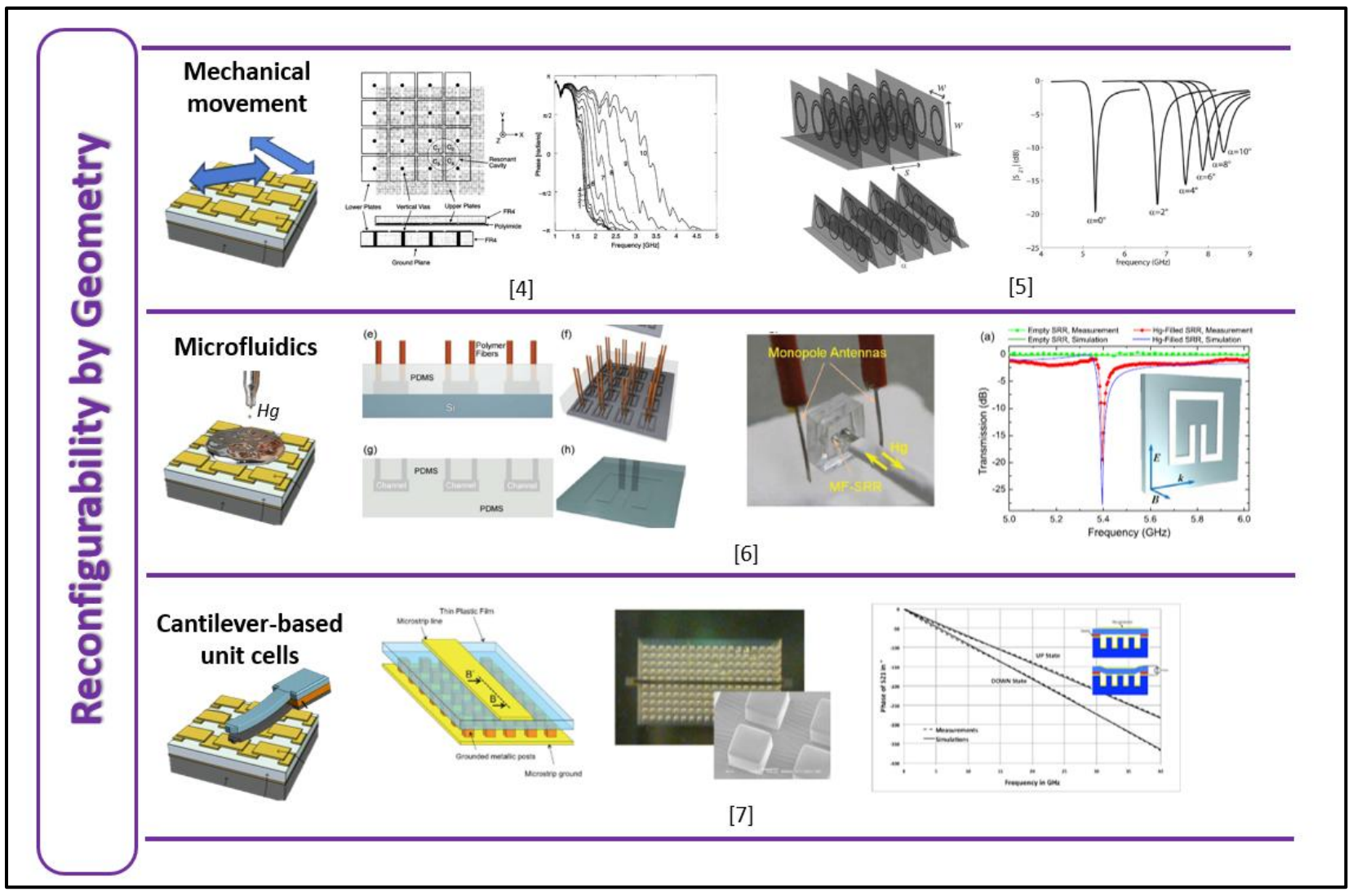

Fig. 3: Relevant examples from the state-of-the-art on reconfigurable metamaterials and metasurfaces using geometrical approach.

- <u>Cantilever-based unit cell</u>: This method employs cantilever-shaped elements within the unit cells. By applying external forces or stimuli, such as magnetic fields or electrostatic fields, the cantilevers can be deformed, causing a variation in the metamaterial's electromagnetic properties, as discussed in [9], [10].

The geometrical tuning approach, while conceptually straightforward, exhibits several limitations that restrict its use in real-world applications. One major limitation is the extremely slow reconfigurability rate. Mechanical actuation mechanisms typically operate in the range of fractions of a Hertz, limiting the dynamic range of how quickly the metamaterial can be adjusted. This makes it unsuitable for applications requiring rapid switching or real-time control. Another challenge is the lack of fine control. Indeed, mechanical tuning techniques often struggle to achieve the precision necessary for fine-grained control over the metamaterial's electromagnetic properties. This limitation can lead to a decline in performance and reduced flexibility in how the device operates. Furthermore, mechanical actuation mechanisms are not very robust against mechanical stress. They are susceptible to wear and tear, making them less durable when exposed to mechanical stress and vibrations. This vulnerability can shorten the lifespan of metamaterial devices and increase the likelihood of malfunctions. Finally, microfluidics tuning, another form of geometrical tuning, adds its own layer of complexity. It often requires intricate microfluidic channel designs and precise control over fluid flow parameters. This complexity can significantly increase the cost of fabrication and maintenance for metamaterial devices, making them less practical for large-scale applications.

These limitations highlight the need for further research and development in geometrical tuning techniques. By addressing these challenges, it would be possible to pave the way for more practical and versatile metamaterial devices that offer dynamic manipulation of electromagnetic properties.

### *3.2. Material approach: relevant examples and fundamental limitations*

Material tuning is based on the use of materials whose electromagnetic characteristics, such as permittivity, permeability, and conductivity, can be varied by using an external stimulus. By embedding these materials in the unit cell, the overall electromagnetic properties of the metastructure can be dynamically controlled, enabling an effective tunability and a real-time control of electromagnetic waves.

As shown in Fig. 4, three primary methods employed for material tuning can be identified:

- <u>Ferroelectric Materials</u>: These materials exhibit a spontaneous electric polarization that can be reversed by an external electric field. By applying an electric field, the permittivity of the ferroelectric material can be modified [11], leading to a change in the metamaterial or metasurface electromagnetic response. Relevant examples falling in this category are reported in Refs. [12]-[17].
- <u>Liquid Crystals</u>: These materials possess a unique orientation-dependent optical and dielectric permittivity. By applying an external electric or magnetic field, the orientation of the liquid crystal molecules can be controlled, altering the material electromagnetic properties. Relevant examples on tunability based on liquid crystals are reported in Refs. [18]-[22]
- <u>Phase-change Materials</u>: These materials can reversibly switch between two distinct structural phases, each of which is characterized by a different electromagnetic property. By applying an external stimulus, such as heat or light, the phase-change material can be transitioned between its phases, leading to a change in the metamaterial or metasurface electromagnetic response. In this category, we can mention the relevant examples reported in Refs. [23]-[27].

It is worth mentioning that other methods may be identified in the state of the art, such as graphene and photo-conducting materials (see, e.g., refs. [28]-[30]), but the limited number of relevant works in the microwave and millimeter wave frequency ranges suggests that, currently, they are less exploitable for conceiving novel electromagnetic devices than the aforementioned ones. Moreover, it is worth to mention that also the presence of nonlinearities, introduced by the use of substrate of inclusions realized using non-linear materials, inherit automatic tunability and memory to the system, if properly polarized around certain operation points. Some examples can be found in [31]-[33], where reconfigurable non-linear metasurfaces operating at optical frequencies have been proposed.

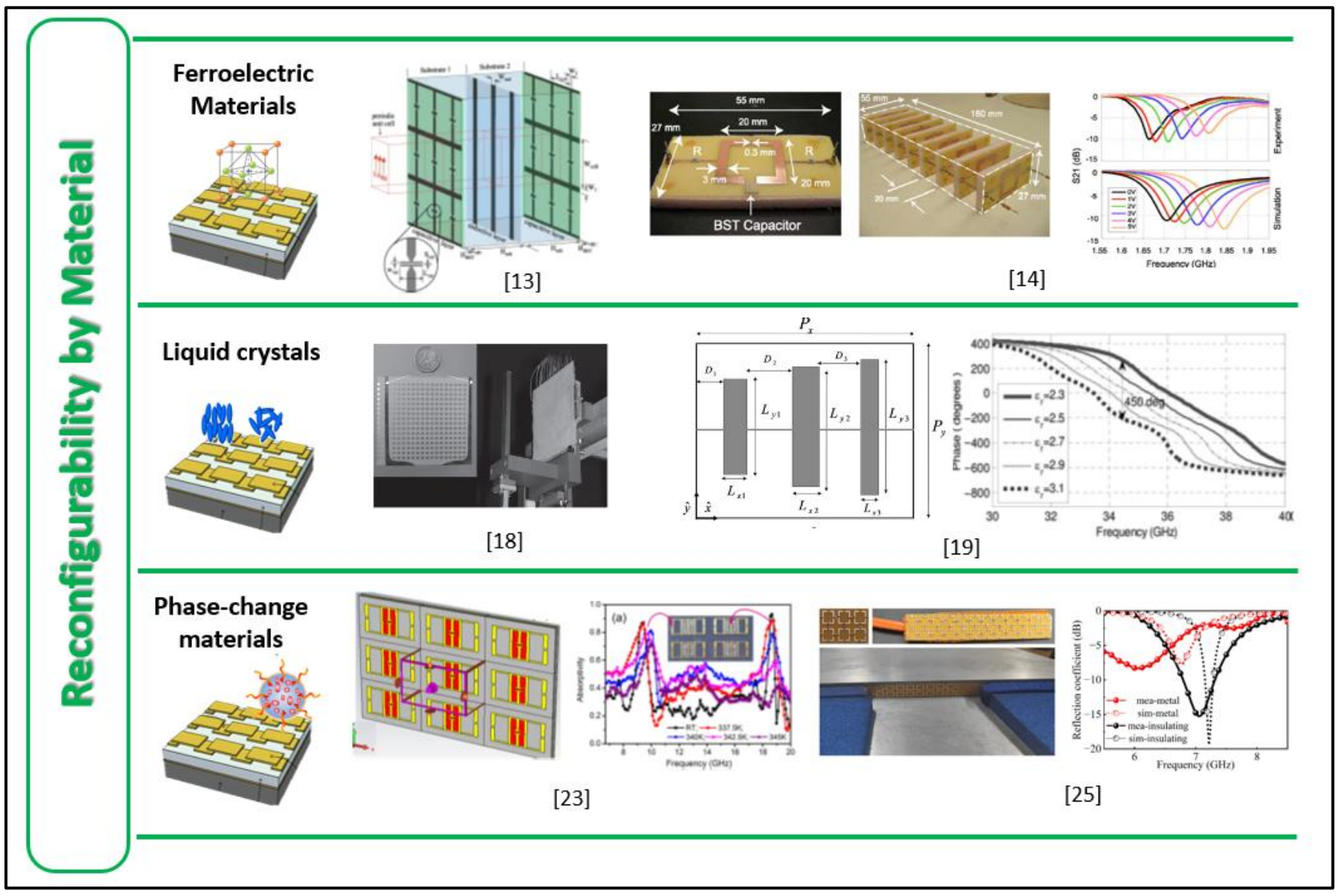

Fig. 4: Relevant examples from the state-of-the-art on reconfigurable metamaterials and metasurfaces using material approach.

However, while advantageous, the discussed material-based reconfigurability comes with limitations that restrict their use in certain applications. For instance, ferroelectric materials can dynamically modulate electromagnetic properties, but their high insertion losses (over 3dB) hinder their applicability in designs requiring a certain level of transmission efficiency. Additionally, their limited beam-steering capabilities due to a low scanning angular aperture (less than 10 degrees) and a reconfigurability rate capped at 50 kHz make them unsuitable for applications demanding rapid switching. Liquid crystals share similar limitations. Although they exhibit tunable electromagnetic properties, their losses, comparable to those of dielectric materials, can limit the performance in low-loss applications. Furthermore, their reconfigurability rate, reaching a maximum of 100 kHz, might not be sufficient for applications requiring extremely fast switching speeds. Finally, phase-change materials exhibit an extremely slow reconfigurability rate (sub-Hz) makes them impractical for applications requiring rapid switching capabilities.

### *3.3. Electronic approach: relevant examples and fundamental limitations*

The subwavelength dimensions that characterize the constitutive elements of metamaterials and metasurfaces have always enabled the possibility to describe their electromagnetic response in terms of electronic circuits that model the main energetic phenomena that take place within a metamaterial and metasurface unit cell. For instance, resistors model the illuminating energy dissipated by the structure, and capacitors and inductors model the electric and magnetic energy storing, respectively. Using simple electric circuits allows to identify in a straightforward way the role of the different geometrical parts composing the metastructure unit cell and how it can be modified to alter their overall electromagnetic response in a certain frequency range. In this scenario, the exploration of electronic circuit integration within the unit cell has been investigated as a promising approach to achieve tunability and reconfigurability. This technique involves embedding active electronic components directly into the metamaterial or metasurface structure, unlocking the potential to manipulate the electromagnetic response in real time and paving the way for a new generation of reconfigurable and tunable electromagnetic devices.

As shown in Fig. 5, the three primary methods employed for electronic tuning include:

- Varactor diode-based method: This method involves the use of voltage-controlled variable capacitors to achieve tunability. Varactors are semiconductor devices that exhibit a capacitance that varies with the applied voltage. This unique property makes them ideal for tuning the resonant frequency of metamaterial and metasurface unit cells by dynamically adjusting the capacitance response of each unit cell, leading to a corresponding change in the overall electromagnetic response of the device. Relevant examples falling in this category are reported in Refs. [34]-[54].
- RF-MEMS-based method: This method utilizes RF MEMS (microelectromechanical systems) devices that can be actuated using electrical signals. By incorporating RF MEMS into metamaterial and metasurface structures, it has been demonstrated that precise and rapid tuning of their electromagnetic properties can be achieved. The mechanical movement of the RF MEMS elements can alter the capacitive response of the metamaterial or metasurface unit cells, leading also in this case to a corresponding change in their resonant frequencies and other electromagnetic characteristics. Relevant examples in the literature falling in this category are reported in Refs. [55]-[64].
- PIN Diode-based method: This method employs PIN diodes as controlling lumped elements of the unit cell. PIN diodes are semiconductor devices that consist of a wide and undoped intrinsic semiconductor region between a p-type and an n-type semiconductor region. Thanks to the very low reverse recovery time of PIN diode, this is the preferred method when fast reconfiguration is required. Moreover, this diode appears more like a resistor than any other non-linear device [65], making it perfect in case of a discrete number of reconfiguration states of the metamaterial and metasurface. In the last year, a very high number of works based on this method have been published in literature. Some of the most relevant works are reported in Refs. [66]-[87].

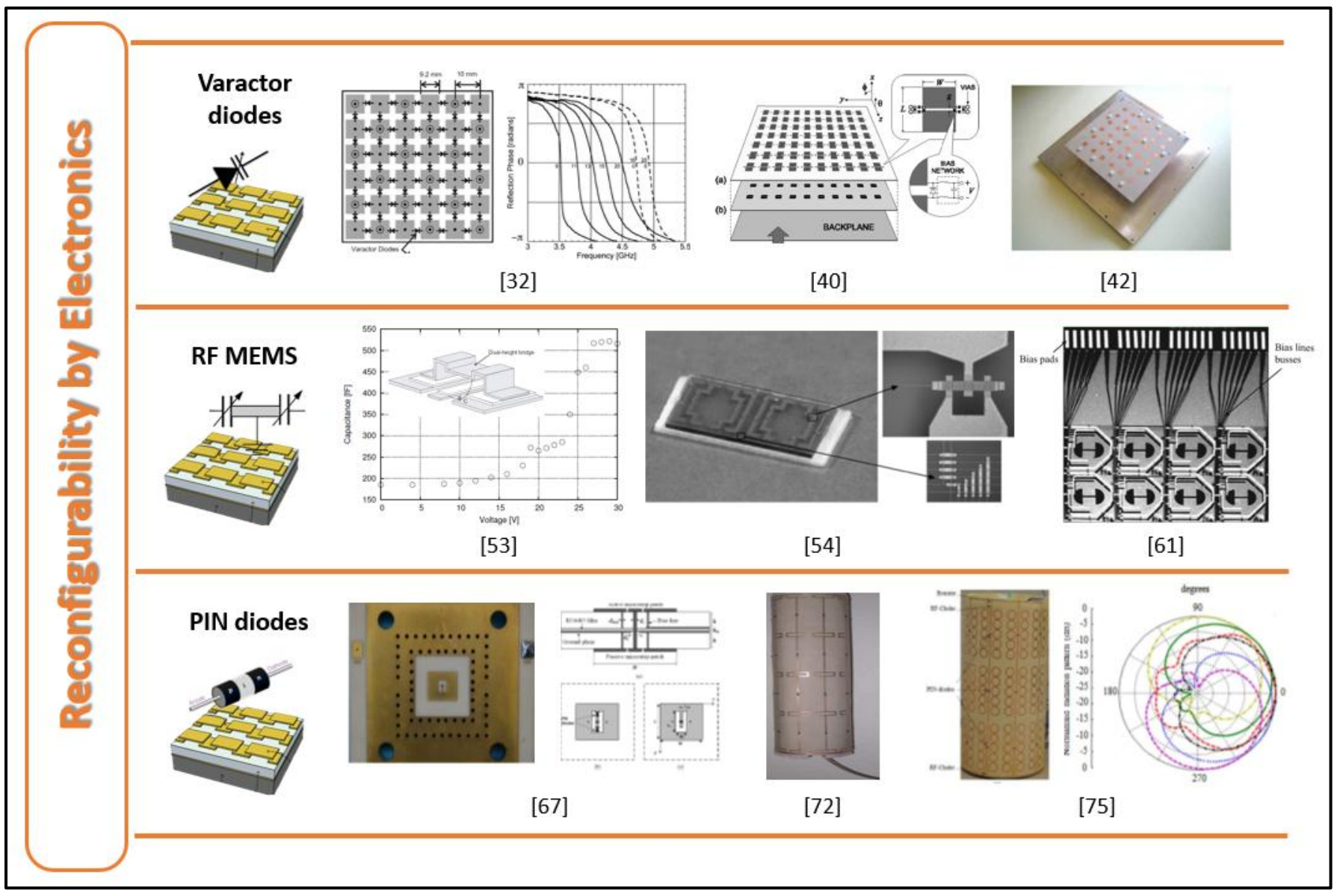

Fig. 5: Relevant examples from the state-of-the-art on reconfigurable metamaterials and metasurfaces using material approach.

Electronic tunability of metamaterials and metasurfaces using varactor diodes, RF MEMS varactors, and PIN diodes has revolutionized the field of electromagnetic control, enabling dynamic manipulation of electromagnetic waves. However, each method faces certain limitations that hinder its applicability in specific scenarios. For instance, varactor diodes, while offering fast switching speeds and broad tuning ranges, suffer from relatively high insertion losses. This can significantly reduce the overall efficiency of the metamaterial or metasurface device. Additionally, their limited power handling capabilities may restrict their use in high-power applications. Finally, maximum frequency of operation is limited to few GHz because the capacitance values required at higher frequencies become too low to be achieved with semiconductors. On the contrary, RF-MEMS varactors offer lower insertion losses due to their mechanical structure, but are limited by their slow switching speeds, typically falling into the kHz range. This makes them unsuitable for applications requiring rapid switching between different electromagnetic states. In addition to this, their fabrication processes can also be complex and expensive, increasing the overall cost of the device. Finally, PIN diodes exhibit a very good level of insertion losses, power handling capabilities and maximum operation frequency. Despite their switching speed is faster than RF MEMS varactors, it rarely exceeds 1 GHz, making it insufficient for certain applications demanding ultra-fast switching. In addition, a single PIN diode offers limited tuning performance as its behavior can just switch between two different states, while the use of multiple PIN diodes significantly increases the complexity of the unit-cell design.

It is worth mentioning that, also for the electronic tuning approach, the use of non-linear electronic elements without external biasing may also lead to self-reconfiguration of the metasurface behavior under certain power or waveform conditions. Some relevant examples for microwave frequencies can be found in [88],[89].

In summary, each electronic tuning method has its own set of advantages and limitations. The choice of the most suitable method depends on the specific application requirements, considering factors such as tuning range, switching speed, power consumption, device size, and cost constraints. Careful consideration of these limitations is crucial for designing and optimizing metamaterial and metasurface devices with the desired functionalities.

## 4. Quasi-static and Dynamic reconfigurability: performances and potential applications

Reconfigurability refers in general to the ability of a system to change its structure or functionality after it has been deployed. It implies that the system can move between different configurations over time, making it dynamic to the external environment. Among the different reconfigurability approaches discussed in Section 3, the electronic reconfigurability is generally preferred in electromagnetic systems because of its natural compatibility with printed circuit board (PCB) technology and simpler driving strategy via electric signals, which allows independent control of each unit cell loaded with a dedicated electronic circuit lumped element. This granular control enables the conception of electrically reconfigurable metamaterials and metasurfaces whose properties can be controlled not only in time, but also in space, realizing spatially dispersive reconfigurable metastructures.

In Fig. 6, we report the impact of the three main methods for achieving electrical reconfigurability in terms of publication volume in the last 20 years. The graph shows that varactor-based method has been exploited since the beginning of the considered period, with a constant increase in the last 15 years and a total of more than 35% of all selected experimental works based on electronic reconfigurability and operating in the microwave frequency range, from L- to Ka-band. This is likely due to their advantages in terms of good reconfiguration speed and continuous tuning ranges. On the contrary, RF MEMS-based method has been deeply investigated as reconfigurable technology for metamaterials and metasurfaces only in a limited period, *i.e.*, in the five-year period from 2006 to 2010, but it was abandoned mainly due to their complex fabrication processes and relatively slow switching speeds.

Indeed, starting from 2010, PIN diode-based metamaterials and metasurfaces have seen a significant increase in popularity, with their share of published works growing from around 4% in the period 2006-2010 to almost 30% in the period 2016-2023. This is likely due to their fast-switching speed and low insertion losses, making them suitable for applications where these factors are critical. Overall, the graph suggests that in the last years, electronic tunability based on diode elements (PINs or Varactors) remains the dominant method for electronic tuning.

Beyond the previously mentioned benefits, electronic reconfigurability offers the remarkable advantage of an exceptionally wide range of reconfiguration speed. Reconfiguration speed is a key parameter for classifying the systems and evaluating whether it is suitable or not for a certain application. Specifically, in the framework of reconfigurable metamaterials and metasurfaces, the reconfiguration speed must be compared with the frequency of the EM wave interacting with it to distinguish two separate operative regimes, *i.e.,* the *quasi-static regime,* and the *dynamic regime*. In the next Sections, we present the current achievable performances and potential applications of reconfigurable metastructures operating in both regimes for conceiving reconfigurable antennas and non-reciprocal systems.

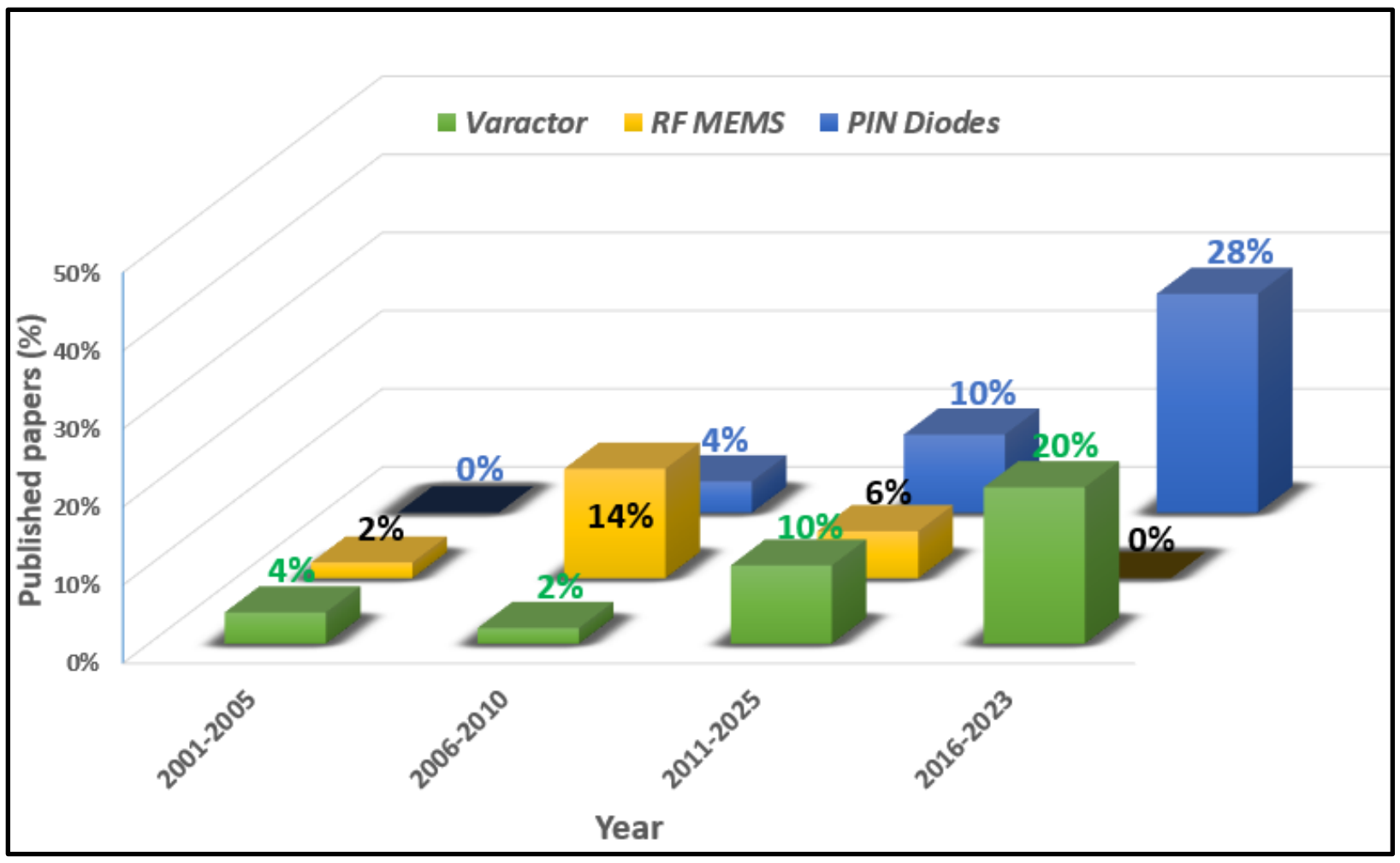

Fig. 6: Percentage of selected works published in the literature in different periods of time for achieving electronic tunability.

## *4.1. Quasi-static reconfigurable MTS for aperture and linear antennas*

The *quasi-static regime* is characterized by a reconfiguration speed much slower than the frequency of the EM field. In this case, the EM field experiences the interaction with an almost time-invariant artificial EM structure since its reconfiguration happens on time scales that are order of magnitudes larger than the EM field temporal periodicity. This kind of regime is particularly suitable in all applications where reconfiguration is required on a time scale that is much wider than the EM field.

A relevant example is the reconfigurable radiation pattern of aperture and linear antennas. These antennas typically radiate an EM field in the microwave frequency range (carrier signal) that is however modulated by a base band signal (modulating signal) with a bandwidth of few MHz. In this case, the required speed in reconfiguration of their beam pattern follows the modulating signal temporal characteristics. In Table I we list some of the most relevant published works in chronological order on reconfigurability in aperture and linear antennas operating in microwave and mm-wave frequency regimes.

TABLE I

Quasi-static metastructures for antennas with electric and radiative reconfigurable characteristics operating in microwave an mm-wave frequency regime.

| | Year / Ref. | Controlled EM property | Operative frequency (F-BW %) | Max deflection angle | Scan loss (at max angle) | In-band average insertion loss | Max Antenna Gain | Reconfiguration element |
|---|---|---|---|---|---|---|---|---|
| **Reconfigurable Aperture Antennas** | **2009 [64]** | Full range<br>Refl. Phase | 34,8 GHz<br>(5,6 %) | ±40° | 5,2 dB | 8,0 dB | 9,2 dBi | *RF Mems switch*<br>N.A. |
| | **2010 [44]** | Full range<br>Trans. Phase | 12,0 GHz<br>(20,8 %) | ±9° | N.A. | 3,0 dB | 16,0 dBi | *Varactor*<br>MACOM<br>MA46585–1 |
| | **2012 [43]** | Full range<br>Trans. Phase | 4,7 GHz<br>(3,2 %) | ±30° | 4,0 dB | 13,0 dB | 8,0 dBi | *Varactor*<br>Philips BB143 |
| | **2012 [46]** | Partial range<br>Trans. Phase | 4,0 GHz<br>(10,0 %) | N.A. | N.A. | N.A. | N.A. | *Varactor*<br>Meditronik<br>MV39002-M46 |
| | **2012 [61]** | Full range<br>Trans. Phase | 5,0 GHz<br>(10,0 %) | ±50° | 0,5 dB | 3,0 dB | 15,0 dBi | *RF Mems varactor*<br>N.A. |
| | **2012 [70]** | Full range<br>Trans. Phase | 9.75 GHz<br>(15,4%) | N.A. | N.A. | 3,0 dB | N.A. | *PIN diode*<br>MACOM<br>MA4AGP907 |
| | **2013 [71]** | 1-bit<br>Trans phase | 9,60 GHz<br>(15,6%) | ±70° | 7,4 dB | 3,0 dB | 22,8 dBi | *PIN diode*<br>N.A. |
| | **2015 [87]** | 2-bit<br>Trans. Phase | 28,50 GHz<br>(14,0 %) | ±45° | 6,0 dB | 2,0 dB | 15,0 dBi | *PIN diode*<br>MACOM<br>MA4AGP907 |
| | **2016 [47]** | Full range<br>Trans. Phase | 5,35 GHz<br>(7,5 %) | ±25° | 2,5 dB | 2,8 dB | 17,3 dBi | *Varactor*<br>N.A |
| | **2018 [72]** | 1-bit<br>Trans. Phase | 11,50 GHz<br>(17,4%) | ±40° | 3,0 dB | 1,2 dB | 21,0 dBi | *PIN diode*<br>MACOM<br>MA4AGBLP912 |
| | **2019 [48]** | Half-range<br>Trans. Phase | 5,75 GHz<br>(1,7 %) | ±60° | 2,0 dB | 5,0 dB | 14,3 dBi | *Varactor*<br>Skyworks SMV1405 |
| | **2019 [45]** | Full range<br>Trans. Phase | 24,6 GHz<br>(N.A.) | ±50° | 5,0 dB | 10,0 dB | N.A. | *Varactor*<br>MACOM<br>MAVR-000120-1411 |
| | **2020 [49]** | Half-range<br>Trans. Phase | 5,15 GHz<br>(7,8 %) | ±40° | 2,6 dB | 1,5 dB | 16,7 dBi | *Varactor*<br>MACOM<br>MA46H120 |
| | **2020 [53]** | Trans./Refl<br>ampl./phase | 3,5 GHz<br>(2,9 %) | ±60° | 0,3 dB | 0,3 dB | N.A. | *Varactor*<br>MACOM<br>MGV125-08 |
| | **2020 [86]** | 2-bit<br>Trans. Phase | 28,50 GHz<br>(10,5 %) | ±60° | 5,0 dB | 3,0 dB | 19,8 dBi | *PIN diode*<br>MACOM<br>MA4AGP907 |
| | **2023 [85]** | Full range<br>Trans. Phase | 30,25 GHz<br>(14,9%) | ±60° | 4,0 dB | 2,0 dB | 28,6 dBi | *PIN diode*<br>MACOM<br>MA4AGBLP912 |
| **Reconfigurable Linear Antennas** | **2010 [75]** | 1-bit<br>Trans. Amplitude | 2,5 GHz<br>(4,0 %) | ±0° | 0 dB | 2,0 dB | 7,5 dBi | *PIN diode*<br>Microchip Technology<br>GMP4201-GM1 |
| | **2011 [74]** | 1-bit<br>Trans. Amplitude | 2,1 GHz<br>(14,3 %) | ±30° | 0 dB | 2,0 dB | 12,0 dBi | *PIN diode*<br>Microchip Technology<br>GMP4201-GM1 |
| | **2013 [73]** | 1-bit<br>Trans. Amplitude | 2,5 GHz<br>(16,3 %) | ±72° | 0 dB | 2,5 dB | 7,5 dBi | *PIN diode*<br>Microchip Technology<br>GMP4201-GM1 |
| | **2015 [82]** | 1-bit<br>Trans. Amplitude | 2,5 GHz<br>(4,1 %) | Bistatic<br>0°, 70° | N.A. | 0,3 dB | 8,9 dBi | *PIN diode*<br>Infineon<br>BAR64-02 |
| | **2016 [76]** | 1-bit<br>Trans. Amplitude | 1,8 GHz<br>(11,1 %) | ±72° | 0 dB | 0 dB | 9,0 dBi | *PIN diode*<br>Infineon<br>BAR64-03 W |
| | **2016 [77]** | 1-bit<br>Trans. Amplitude | 3,8 GHz<br>(31,2 %) | ±0° | 0 dB | 2,00 dB | 8,5 dBi | *PIN diode*<br>Microchip Technology<br>GMP4201-GM1 |
| | **2016 [78]** | 1-bit<br>Trans. Amplitude | 2,1 GHz<br>(9,5 %) | ±180° | 0 dB | 0 dB | 8,9 dBi | *PIN diode*<br>N.A. |
| | **2017 [50]** | Trans. Window | 1,9 GHz (36,8 %) | ±180° | N.A. | 2,0 dB | 10,0 dBi | *Varactor* N.A: |
| | **2018 [79]** | 1-bit Trans. Amplitude | 30,0 GHz (3,3 %) | ±180° | 0 dB | 0 dB | 9,0 dBi | *PIN diode* N.A. |
| | **2021 [80]** | 1-bit Trans. Amplitude | 1,9 GHz (15,8 %) | ±180° | 2,0 dB | 0 dB | 6,8 dBi | *PIN diode* Infineon BAR64-03 W |
| | **2022 [51]** | Antenna operative frequency | 1,0 GHz (10 %) | N.A. | N.A. | N.A. | N.A. | *Varactor* Microsemi GC15006 |
| | **2023 [81]** | 1-bit Trans. Amplitude | 4,1 GHz (41,5 %) | N.A. | N.A. | 0,1 dB | N.A. | *PIN diode* NPX BAP70-03 |

### *4.2. Dynamic reconfigurability for artificial magnet less non-reciprocity*

The *dynamic regime* is characterized by a reconfiguration speed faster than the one used for achieving quasi-static reconfigurability. It is often comparable with the frequency of the illuminating electromagnetic field and periodic over time among a finite number of states. This configuration allows to enable a frequency mixing process at metasurface level between the illuminating EM field and the modulating signal used to modulate the metastructure parameters. One of the most investigated phenomena based on dynamic reconfigurability is the artificial magnet less non-reciprocity. In these systems, the EM wave experiences two different transfer functions when interacting with the dynamic reconfigured metamaterial or metasurface, making the system non-reciprocal. In Table II we list some of the most relevant published works in chronological order on artificial non-reciprocity in metamaterials and metasurfaces obtained via dynamic reconfiguration of the material and surface properties.

TABLE II

Dynamic metastructures for artificial magnet less non-reciprocity operating in microwave an mm-wave frequency regime.

| | Year / Ref. | Controlled EM property | Operative frequency | Modulation frequency | In-band average IL | Non-reciprocal isolation | Reconfiguration element |
|---|---|---|---|---|---|---|---|
| **Non-reciprocal devices based on dynamic reconfigurability** | **2013 [36]** | Permittivity function | 8,9 GHz | 500 MHz | 1,0 dB | 30 dB | *Varactor* N.A. |
| | **2014 [38]** | Permittivity function | 0.4–1.8 GHz | 4.23 GHz | 2,0 dB | 20 dB | *Varactor* M/A-COM GaAs hyperabrupt diodes |
| | **2018 [39]** | Transmission phase | 4,0 GHz | N.A. | N.A. | 30 dB | *Varactor* Skywork SMV1405 |
| | **2020 [35]** | Reflection phase | 3,15 GHz | 0,5 MHz | 2,0 dB | 4 dB | *Varactor* Infineon BB535 |
| | **2020 [37]** | Transmission phase | 10,0 GHz | 1 GHz | 1,0 dB | 20 dB | *Varactor* MACOM MAVR-000120-1411 |

## 5. Conclusions

In conclusion, in this article, we have explored the exciting field of reconfigurable metasurfaces, highlighting their potential to revolutionize antenna technology. We reviewed how traditional metasurfaces, while powerful, lacked the ability to adapt to changing demands. However, recent advancements in integration enabled technologies that have unlocked real-time reconfigurability, paving the way for antennas with unprecedented flexibility. Our analysis of the technical approaches and limitations provided valuable insights into the current state-of-the-art for reconfigurable metasurfaces operating in the microwave regime. Furthermore, we explored the potential of both static and dynamic reconfigurability, showcasing their promise for advanced antenna functionalities and non-reciprocal systems. As research continues to push the boundaries of this technology, we can expect reconfigurable metasurfaces to play a pivotal role in shaping the future of antennas and electromagnetic wave manipulation.